\documentclass[a4paper,11pt]{article}
\pdfoutput=1
\usepackage{jcappub}
\usepackage[T1]{fontenc}
\DeclareUnicodeCharacter{2500}{--}
\usepackage{booktabs}
\usepackage{placeins}
\usepackage{orcidlink}

\newcommand{\vfit}{\mathrm{km^2\,s^{-2}}}
\newcommand{\vfour}{\times10^{4}\,\vfit}

\title{Flat megaparsec-scale rotation curves as an artifact of photometric isolation}

\author[a]{Qinxun~Li\,\orcidlink{0000-0003-3616-6486},}
\author[a]{Kyle~Dawson\,\orcidlink{0000-0002-0553-3805},}
\author[b]{Martin~Kilbinger\,\orcidlink{0000-0001-9513-7138},}
\author[c]{Shurui~Lin\,\orcidlink{0009-0000-5381-7039},}
\author[d]{Wentao~Luo\,\orcidlink{0000-0003-1297-6142},}
\author[a]{and Zheng~Zheng\,\orcidlink{0000-0003-1887-6732}}

\affiliation[a]{Department of Physics and Astronomy, University of Utah,\\115 South 1400 East, Salt Lake City, UT 84112, USA}
\affiliation[b]{Universit\'e Paris-Saclay, Universit\'e Paris Cit\'e, CEA, CNRS, AIM,\\91191 Gif-sur-Yvette, France}
\affiliation[c]{Department of Astronomy, University of Illinois Urbana-Champaign,\\1002 West Green Street, Urbana, IL 61801, USA}
\affiliation[d]{School of Aerospace Information, Hefei Institute of Technology,\\6 Zhizhong Road, Hefei, Anhui 238706, China}

\emailAdd{qinxun.li@utah.edu}

\abstract{
Flat rotation curves of galaxies at kpc scale have been interpreted as evidence for dark matter. An alternative phenomenology, Modified Newtonian Dynamics (MOND), predicts that the flatness extends to the Mpc scale, whose observational detection is claimed by a recent weak-lensing measurement, as a challenge to dark matter.
Selecting isolated galaxies with spectroscopic redshifts, we find clear evidence that their rotation curves decline at $2.6\sigma$. The declining rotation curves are consistent with Navarro--Frenk--White halos and reject the flat model predicted by MOND at $6$--$7\sigma$. In dense environments, the two-halo contribution or the satellite contamination is responsible for flat or rising curves at large radii. The root reason for the MOND-like flat rotation curves is a failure to select isolated galaxies from photometric redshifts. We demonstrate this by injecting redshift errors into the spectroscopic sample.
}


\begin{document}
\maketitle
\flushbottom

\section{Introduction}
\label{sec:intro}

The missing mass problem, or dynamical mass excess over luminous mass, has stood at the center of extragalactic astrophysics and cosmology for nearly a century \citep{Zwicky1933}. On galactic scales, the clearest evidence of this discrepancy appears in circular-velocity profiles, $V_{\rm c}^2(R)=GM(<R)/R$, where $M(<R)$ is the mass enclosed within radius $R$ and $G$ is Newton's gravitational constant. The self-gravity of an exponential stellar disk produces a Keplerian decline, $V_{\rm c}(R)\propto R^{-1/2}$, at sufficiently large radii \citep{Freeman1970}. Instead, rotation curves from gas observations remain approximately flat out to the outermost detectable radii across a wide range of methods and galaxy populations \citep{Rubin1978,Rubin1980,Bosma1981,SofueRubin2001,deBlok2008,Lelli2016}. The standard explanation invokes extended halos assembled through hierarchical gravitational clustering of cold dark matter \citep{WhiteRees1978,FallEfstathiou1980,MoMaoWhite1998}.

Within the standard $\Lambda$ cold dark matter ($\Lambda\mathrm{CDM}$) paradigm, the relaxed density profiles of these halos follow the Navarro--Frenk--White (NFW) form, steepening from an inner $\rho\propto r^{-1}$ cusp to $\rho\propto r^{-3}$ at large radii \citep{Navarro1997}. Individual dark matter halos have finite extents, leading to declining circular velocities at sufficiently large radii.
An alternative explanation of the missing  mass is from Modified Newtonian Dynamics \citep[MOND,][]{Milgrom1983,BekensteinMilgrom1984}, which modifies the gravitational law in the low-acceleration regime. Instead of hidden mass, MOND attributes the excess gravity to the effective acceleration, which approaches $g=\sqrt{g_{\rm N}a_0}$ for $g_{\rm N}\ll a_0$, where $a_0\simeq1.2\times10^{-10}\,\mathrm{m\,s^{-2}}$ is a characteristic acceleration scale \citep{SandersMcGaugh2002,FamaeyMcGaugh2012,BanikZhao2022}. For a strictly isolated galaxy, $g_{\rm N}\propto R^{-2}$ therefore yields $g\propto R^{-1}$ at large radii, predicting an indefinitely flat rotation curve. In the relativistic extensions reviewed by \citet{FamaeyMcGaugh2012}, the weak-field lensing potential equals the dynamical potential. So, we can infer kinematics from lensing to test MOND \citep{Brouwer2021,Mistele2024a,Mistele2024}.

Observational tests of the competing predictions of MOND and the NFW dark matter profile are limited by the radial reach of dynamical tracers. Gas kinematics trace rotation curves to a few tens of kiloparsecs, well inside typical halo virial radii ($r_{200\rm c}\sim 150$--$300\,\mathrm{kpc}$) \citep{Rubin1980,Bosma1981,SofueRubin2001,deBlok2008,Lelli2016}. Weak gravitational lensing bypasses this limit by tracing the gravitational deflection of light from background sources. Galaxy--galaxy lensing measures their coherent shape distortions, yielding the excess surface mass density $\Delta\Sigma(R)=\overline{\Sigma}(<R)-\Sigma(R)$ from tens of kiloparsecs to several megaparsecs \citep{Brainerd1996,Fischer2000,Sheldon2004,Kilbinger2015,Mandelbaum2018,2018ApJ...862....4L,2024ApJ...960...71Z,2025ApJ...992..171C}. Such measurements have been used to test theories of modified gravity \citep[e.g.][]{Brouwer2017,Brouwer2021,Luo2021,Mo2025,2025ApJ...984..101M,2024ApJ...969..119W,2024ApJ...974....7W}. The singular isothermal sphere (SIS, $\Delta\Sigma\propto R^{-1}$), which produces indefinitely flat circular-velocity profiles as predicted by MOND for isolated galaxies, was strongly disfavored compared with NFW halos around luminous red galaxies \citep{Mandelbaum2006} and galaxy clusters \citep{Okabe2010, Shan2014}. Beyond the central halo, surrounding matter from other structures contributes increasingly to the outer mass distribution through the two-halo term \citep{Seljak2000,CooraySheth2002,ParanjapeSheth2021}. So, while isolated halos predict declining circular velocities at large radii, halos in high-density environments can have drastically different outer rotation curves due to environmental contributions.

Recently, however, \citet{Mistele2024} reported a striking result that galactic circular-velocity profiles remain flat from $50\,\mathrm{kpc}$ out to $R\sim1\,\mathrm{Mpc}$, several times larger than typical $\Lambda\mathrm{CDM}$ virial radii. They build the analysis on the Kilo-Degree Survey (KiDS) weak-lensing measurements of \citet{Brouwer2021} around photometrically selected isolated galaxies. They infer radial accelerations and equivalent circular velocities with their new spherical deprojection method \citep{Mistele2024a}. The MOND white paper \citep{2026arXiv261215663L} quotes this observation as a crucial extremely-low-acceleration test that ``[O]nly MOND survives''.

Such megaparsec-scale flatness is in tension with previous weak-lensing analysis. One possible reason is that the deprojection method is more sensitive to the outer profile than the traditional $\Delta\Sigma$ statistic. However, as a linear integral transform, the deprojection automatically preserves the likelihood of the measured $\Delta\Sigma$, if the covariance is propagated correctly. Another reason for the discrepancy may be the isolation criterion. \citet{Mistele2024a,Mistele2024} claimed that their isolation selection is stricter than that of \citet{Brouwer2021}, which should exclude potential contamination from neighboring halos. In mock catalogs, however, \citet{Brouwer2021} found that photometric redshift errors raise the signal of the isolated sample by about 30\% at $R>0.3\,\mathrm{Mpc}$. They therefore restricted their model tests to smaller radii. Several reanalyses of \cite{Mistele2024} measurements proposed different explanations. \citet{DelPopoloChan2025} argued that alternative stellar-to-halo mass relations and virial-radius definitions can bring NFW predictions closer to the observed profiles. \citet{ChanZhangDelPopolo2025} proposed that the lenses may reside in larger, group-scale halos, while \citet{MeduriDesai2026} found that NFW models still struggle to reproduce all stellar-mass bins under a wider range of halo prescriptions.

In this paper, we demonstrate that the photometric isolation fails to select a stable isolated sample, and that contamination from redshift errors plays a decisive role in flattening the rotation curve. We use redshifts from the Bright Galaxy Survey (BGS) sample \citep{Hahn2023} of the Dark Energy Spectroscopic Instrument (DESI) Year One sample (DR1; \citep{DESI2025DR1}) to identify isolated galaxies. With the Dark Energy Camera All Data Everywhere (DECADE) and Dark Energy Survey (DES) Year 3 shape catalogs \citep{Anbajagane2025,Gatti2021}, we reconstruct the megaparsec-scale rotation curves around these galaxies from weak lensing measurements. We adopt a flat cosmology with $H_0=70\,\mathrm{km\,s^{-1}\,Mpc^{-1}}$ and $\Omega_{\rm m}=0.3$. To match \citet{Mistele2024}, we use $\Omega_{\rm m}=0.2793$ in the KiDS isolation reproduction of Section~\ref{sec:methods}. We use physical distances throughout the paper except when explicitly stated otherwise.

\section{Methodology}
\label{sec:methods}

\subsection{KiDS lens samples}

We start by reproducing the measurement of \citet{Mistele2024a,Mistele2024}. They suppressed the contribution of nearby galaxies by rejecting lenses with a sufficiently massive neighbor within a three-dimensional radius of $4\,\mathrm{Mpc}/h_{70}$. Their parent sample for isolation selection is KiDS-Bright, the $r<20$ sample from the Kilo-Degree Survey (KiDS; Appendix~\ref{app:data}). As detailed in Appendix~\ref{app:photoz}, we reproduce their isolated sample.
For comparison, we construct a control sample from the same parent catalog without an environmental cut. For each isolated lens, we draw one control galaxy matched in stellar mass, ANNz2 redshift, and extinction-corrected $u-r$ color (Appendix~\ref{app:control}).

\subsection{Rotation curves from lensing}

For a lens at angular-diameter distance $D_{\rm l}$ and a source at $D_{\rm s}$, an angular separation $\theta$ corresponds to the physical projected separation $R=D_{\rm l}\theta$. The projected density and convergence are
\begin{equation}
 \Sigma(R)=\int_{-\infty}^{\infty}\rho(R,\Pi)\,\mathrm{d}\Pi,
 \qquad
 \kappa(R)=\frac{\Sigma(R)}{\Sigma_{\rm crit}},
 \qquad
 \Sigma_{\rm crit}(z_{\rm l},z_{\rm s})
 =\frac{c^2}{4\pi G}
  \frac{D_{\rm s}}{D_{\rm l}D_{\rm ls}},
 \label{eq:kappa}
\end{equation}
where $\Pi$ is the line-of-sight coordinate, $\Sigma_{\rm crit}$ is the critical surface density, $D_{\rm ls}$ is the angular-diameter distance from lens to source and $c$ is the speed of light. The azimuthally averaged tangential shear is set by the difference between the mean surface density inside $R$ and the local surface density:
\begin{equation}
 \overline{\Sigma}(<R)=\frac{2}{R^2}\int_0^R \Sigma(R')R'\,\mathrm{d}R',
 \qquad
 \gamma_{\rm t}(R)=\overline{\kappa}(<R)-\kappa(R)=\frac{\Delta\Sigma(R)}{\Sigma_{\rm crit}},
 \label{eq:deltasigma}
\end{equation}
with $\Delta\Sigma(R)=\overline{\Sigma}(<R)-\Sigma(R)$. We measure the lensing shears $\gamma_{\rm t}$ and $\gamma_\times$ by stacking the corresponding ellipticity components, $e_{\rm t}$ and $e_\times$, defined relative to the lens--source position angle, weighted by the lensing efficiency and calibrated for shear response (Appendix~\ref{app:lensing}).

We adopt the measurement, reconstruction, and evaluation of \citet{Mistele2024a,Mistele2024}.
Under spherical symmetry, the equivalent circular-velocity profile follows from the excess surface density $\Delta\Sigma$ through \citep{Mistele2024a}
\begin{equation}
 V^2(R)=4GR\int_0^{\pi/2}\Delta\Sigma(R/\sin\theta)\,\mathrm{d}\theta .
 \label{eq:deprojection}
\end{equation}
With the KiDS-1000 weak lensing sample \citep{Giblin2021}, we estimate $\Delta\Sigma$ with \textsc{dsigma} \citep{Lange2022} in logarithmic radial bins over $0.05<R/\mathrm{Mpc}<5$ (Appendix~\ref{app:lensing}). We continue the profile as $\Delta\Sigma\propto R^{-1}$ beyond the last measured bin for the rotation curve reconstruction. The only difference is that we stack $\Delta\Sigma$ instead of $V^2$.

\subsection{Model comparisons}

To quantify the shape of the outer rotation curve without assuming a physical model, we fit
\begin{equation}
 V^2(R)=a+b\ln[R/(0.5\,\mathrm{Mpc})] .
 \label{eq:slope}
\end{equation}
Here $b=0$ corresponds to a flat rotation curve. The primary fitting interval is chosen as $0.3<R/\mathrm{Mpc}<1$.

We also compare the reconstructed $V^2(R)$ against two physical models: an NFW halo with free $M_{200\rm c}$ and $c_{200\rm c}$, and an SIS with one free amplitude (Appendix~\ref{app:models}). For the NFW model, $r_{200\rm c}$ encloses a mean density $200\rho_{\rm crit}(z)$, $r_{\rm s}=r_{200\rm c}/c_{200\rm c}$. Its density and mass profiles are \citep{Navarro1997}
\begin{equation}
 \rho_{\rm NFW}(r)=\frac{\rho_{\rm s}}{x(1+x)^2},
 \qquad
 m(x)=\ln(1+x)-\frac{x}{1+x}.
 \label{eq:nfwdensity}
\end{equation}
with $x=r/r_{\rm s}$.
The parameters obey $M_{200\rm c}=4\pi\rho_{\rm s}r_{\rm s}^3m(r_{200\rm c})$, and the enclosed mass and circular speed are $M_{\rm NFW}(<r)=4\pi\rho_{\rm s}r_{\rm s}^3m(x)$ and $V_{\rm NFW}^2(r)=4\pi G\rho_{\rm s}r_{\rm s}^2m(x)/x$. We parameterize the SIS by its constant circular-speed amplitude $V_{\rm SIS}^2$. Its density, projected density, and circular speed are
\begin{equation}
 \rho_{\rm SIS}(r)=\frac{V_{\rm SIS}^2}{4\pi G r^2},
 \qquad
 \Sigma_{\rm SIS}(R)=\Delta\Sigma_{\rm SIS}(R)=\frac{V_{\rm SIS}^2}{4GR},
 \qquad
 V_{\rm SIS}^2(r)=V_{\rm SIS}^2.
 \label{eq:sisprofiles}
\end{equation}
We compare the models in two ways. First, we fit the parameters in the inner region at $R<0.3\,\mathrm{Mpc}$ and predict the primary interval $0.3<R/\mathrm{Mpc}<1$. We propagate the parameter uncertainty and the inner--outer covariance to linear order. Second, we fit the full profile at $R<1\,\mathrm{Mpc}$ and compute $\Delta\chi^2=\chi^2_{\rm SIS}-\chi^2_{\rm NFW}$, which is positive when NFW fits better. We convert $|\Delta\chi^2|$ to a Gaussian significance $\sigma_{\rm cmp}=\sqrt{|\Delta\chi^2|}$ for one additional parameter (Appendix~\ref{app:models}).

\subsection{The isolated stack is underdense in 2D}
\label{sec:selectioneffect}

\begin{figure}[!t]
 \centering
 \includegraphics[width=0.55\textwidth]{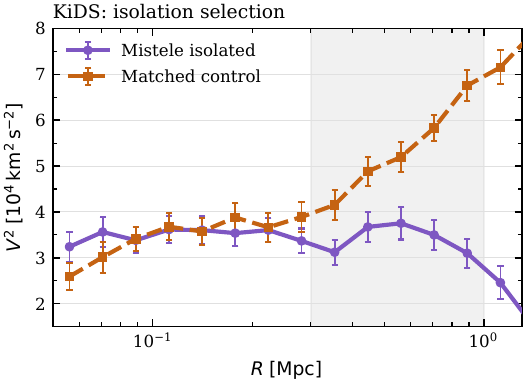}
 \caption{Lensing-inferred $V^2(R)$ under photometric isolation. Circles and the solid line show the ``isolated'' KiDS lenses of \citet{Mistele2024a}, and squares and the dashed line their matched control sample without an environmental cut. The shaded region is $0.3<R/\mathrm{Mpc}<1$.}
 \label{fig:misteleselection}
\end{figure}

We validated our measurement pipeline by reproducing the approximately flat $V^2$ profile for the isolated sample of \citet{Mistele2024a,Mistele2024}, as shown in Figure~\ref{fig:misteleselection}. Different from the \citet{Mistele2024a} sample, the control sample has a rising rotation curve, with a slope difference of $(-2.95\pm0.61)\vfour$ between the two samples. At smaller radii, their $R\Delta\Sigma$ profiles are consistent, pointing to similar central halo populations. Therefore, the big difference at large radii comes from the different environments of the isolated and the control samples rather than lens properties. \citet{Brouwer2021} could thus rely on photometric isolation, because their model tests were limited to $R<0.3\,\mathrm{Mpc}$, where the environment selection makes no difference. 

So, the \citet{Mistele2024} criterion can select a sample with a lower large-scale density than a random selection. Environments can significantly change the slope of rotation curves. Now, the problem is whether their selection is sufficient to avoid environmental effects.

\section{Rotation curves of the spectroscopic galaxy samples}
\label{sec:results}

\subsection{Spectroscopic samples}
\label{sec:env}

Starting from DESI DR1 BGS Bright, we build the parent sample by selecting the central galaxies of the Gfinder group catalog \citep{Yang2007,Yang2021} with reliable redshifts at $0.1<z<0.4$. Because the DR1 coverage is inhomogeneous, we require high coverage fraction of both the DESI observation pointings and the background DECam weak-lensing sources around each galaxy (Appendix~\ref{app:cuts}). We adopt redshifts from the DESI spectroscopic pipeline Redrock \citep{Bailey2026} and stellar masses from FastSpecFit \citep{Moustakas2026}. 

We define neighbors as galaxies in a cylinder with $4\,\mathrm{Mpc}$ radius and $|\Delta v|<1000\,\mathrm{km\,s^{-1}}$ height, so that peculiar velocities, especially the Finger-of-God effect, would not break the isolation. Instead of excluding all neighbors, we use two complementary definitions of isolation. The environment samples rank every lens by the neighbor counts weighted with projected distance, as a relative measure of the large-scale environment. The veto sample contains lenses without a comparable companion within a projected $1\,\mathrm{Mpc}$. This criterion is absolute but local: a lens can pass the veto while lying in a dense environment beyond the veto aperture. 

\paragraph{Environment samples}
For every lens, we form a continuous score
\begin{equation}
 S=\sum_i \exp[-(R_{{\rm p},i}/2\,\mathrm{Mpc})^2/2],
 \label{eq:envscore}
\end{equation}
which sums over all neighbors. We use this continuous score instead of a simple veto to make sure that large-scale environment is captured, and to avoid the artificial noise from discrete neighbor counts. 
We rank $S$ within cells of stellar mass and redshift, convert the rank to a percentile $E$ between 0 and 1, and define LOW ($E<0.30$), MID ($0.30\leq E<0.70$), and HIGH ($E\geq0.70$; Appendix~\ref{app:envrank}). In this way, their stellar mass and redshift distributions are matched.
We count only neighbors above half the lens stellar mass, whereas \citet{Mistele2024a,Mistele2024} counted any neighbor above a tenth of the lens stellar mass. We further weight LOW, MID, and HIGH to a common distribution in stellar mass, redshift, $g-r$ color, and morphology, reassuring that no extra differences in rotation curves arise from the lens properties.

\begin{figure}[!t]
 \includegraphics[width=\textwidth]{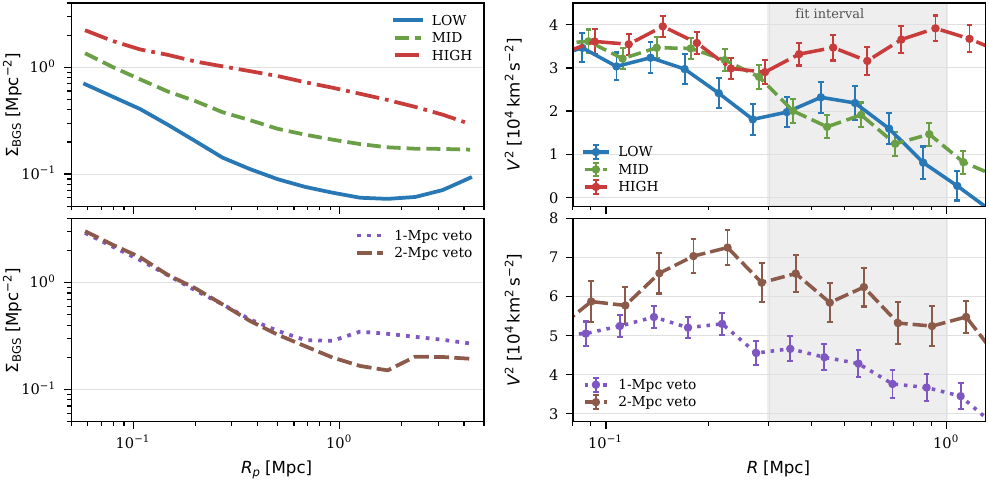}
 \caption{Spectroscopic neighbor density (left) and lensing-inferred $V^2(R)$ (right). Top: the matched environment samples LOW, MID, and HIGH. Bottom: the depth-limited veto samples, with the 2-Mpc aperture shown as a test of the 1-Mpc sample. Left: surface density of reliable spectroscopic DESI BGS neighbors with $|\Delta v|<1000\,\mathrm{km}\,\mathrm{s}^{-1}$ versus projected separation. Right: the shaded band is the primary interval, fixed before the lensing measurement. The points have correlated errors, and the slopes are fitted with the full covariance.}
 \label{fig:v2}
\end{figure}

As a validation of the selection, we compare the spectroscopic neighbor surface density around these samples. We find that the projected density is lowest around LOW and highest around HIGH across all measured scales (Figure~\ref{fig:v2}, top left). The densities include neighbors of all luminosities.

\paragraph{Veto sample}
The veto samples are introduced to mimic the selection of \citet{Mistele2024a,Mistele2024} more closely. It has a slightly different parent sample, whose redshift extends to $0.05\leq z\leq0.50$ and is covered by at least three DESI tiles (Appendix~\ref{app:veto}). We veto a lens that has a companion at least half as luminous in the $z$ band at $R_{\rm p}<1\,\mathrm{Mpc}$. A lens can be vetoed only if its qualifying neighbors have spectra, putting a requirement on spectroscopic completeness. We keep only lenses with extinction corrected magnitude $z\leq17.75$, whose qualifying neighbors are then brighter than $m_z=18.5$. At this magnitude, 89 to 95\% of Gfinder galaxies have a reliable redshift. The 1-Mpc veto sample contains 66,218 lenses.

\subsection{Isolated galaxies have declining rotation curves}
\label{sec:decline}

\begin{figure}[!t]
 \centering
 \includegraphics[width=1\textwidth]{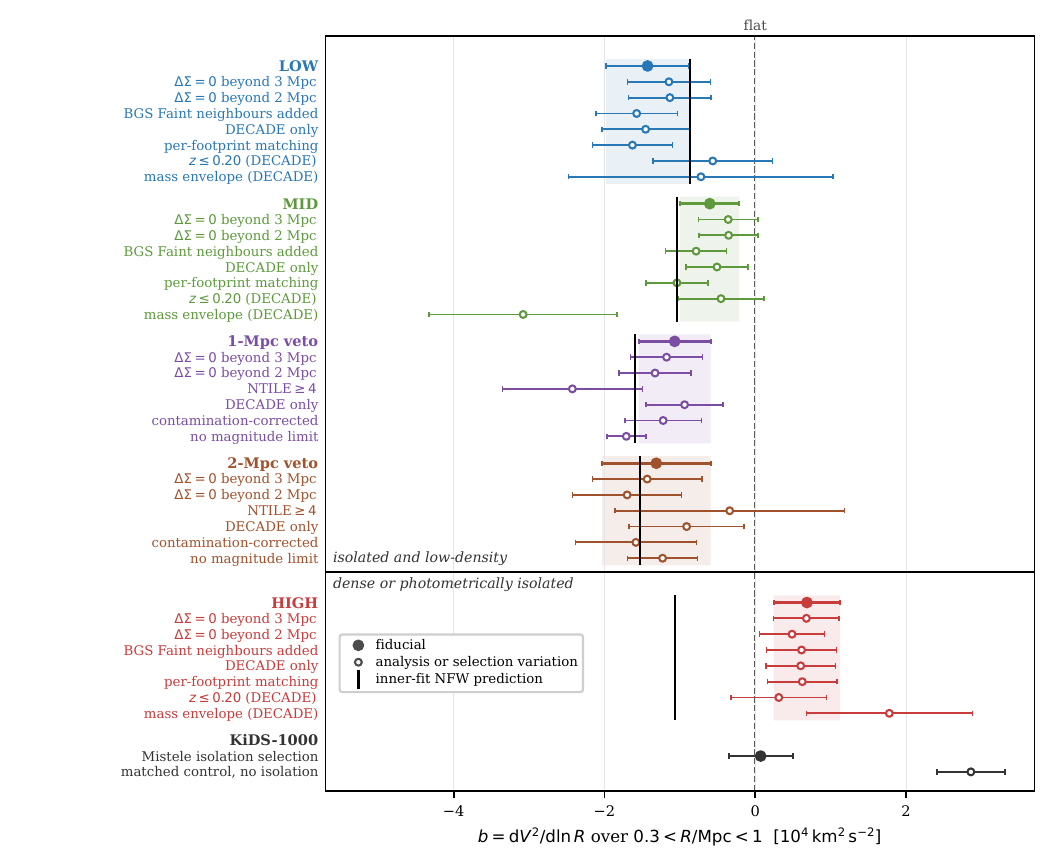}
 \caption{Primary-interval slope $b$ of the deprojected $V^2$ for every sample and variation. Rows above the solid line are the low-density (LOW, MID) and spectroscopically isolated (1- and 2-Mpc veto) samples. Rows below it are HIGH and the KiDS selection of \citet{Mistele2024a} with its matched control. Filled circles and shaded bands are the fiducial measurements and their $1\sigma$ ranges. Open circles are analysis or selection variations (Appendix~\ref{app:nulls}). Vertical lines are the slopes of the inner-fit NFW predictions for the fiducial measurement of each sample. The rows share lenses and are not independent.}
 \label{fig:bforest}
\end{figure}

The rotation curve declines around the low-density, i.e. isolated, lenses, as shown in Figure~\ref{fig:v2} and Table~\ref{tab:nfwsis}. We first measure the slope $b$ defined in equation~\eqref{eq:slope}, which does not depend on physical models. Over the primary interval $0.3<R/\mathrm{Mpc}<1$, we get negative $b$ at $2.6\sigma$ for the LOW sample, indicating declining rotation curves. Figure~\ref{fig:bforest} shows these slopes under all the analysis and selection variations of this paper (Appendix~\ref{app:nulls}). The decline persists under most variation of the measurement and of the selection. 

\begin{figure}[!t]
 \includegraphics[width=\textwidth]{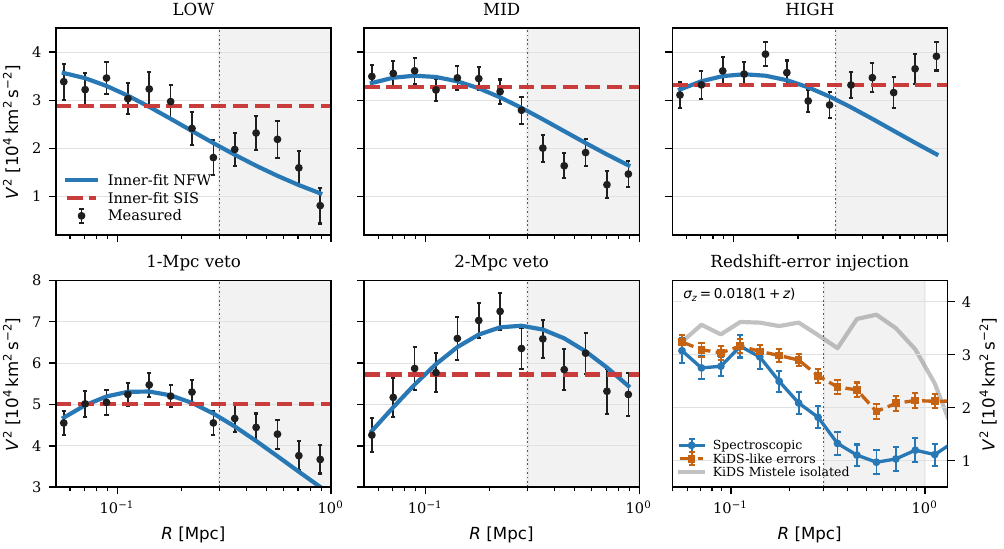}
 \caption{First five panels: NFW and SIS models fitted to the eight measurements at $R<0.3\,\mathrm{Mpc}$. Points are the measured $V^2$, solid curves the fitted NFW profiles, and dashed lines the fitted SIS profiles. The shaded interval contains the five outer measurements used only for prediction. The veto-sample panels have a larger vertical range; the 2-Mpc veto panel is shown as a test of the 1-Mpc aperture. Bottom right: the isolation criterion of \citet{Mistele2024} applied to DESI with spectroscopic redshifts (circles, solid line) and with one realization of Gaussian errors with $\sigma_z=0.018(1+z_{\rm spec})$ (squares, dashed line). These two curves are random-subtracted DECADE and DES Y3 measurements. The KiDS isolated curve of Figure~\ref{fig:misteleselection} is repeated as a gray reference.}
 \label{fig:nfwsis}
\end{figure}

We further compare the NFW and SIS models (Appendix~\ref{app:models}), as the predictions of dark matter halos and MOND, respectively. 
On the LOW sample, we first fit both models at the central-halo-dominated radii $R<0.3$Mpc. In this regime, NFW already yields a better fit than SIS. 
Then, we compare the prediction of both constrained models with the reconstructed $V^2(R)$ at $0.3<R/\mathrm{Mpc}<1$, where \citet{Mistele2024} reported flat rotation curves. At this scale, the declining rotation curve strongly favor an NFW halo (Figure~\ref{fig:nfwsis}). The constant circular velocity prediction of SIS fails at $4.5\sigma$. We also do the model comparison at full scale.
In this full fit, NFW is preferred over SIS at $6.1\sigma$ (Table~\ref{tab:nfwsis}). The 1Mpc-veto sample shows the same declining rotation curve and preference for NFW over SIS (Figures~\ref{fig:v2} and \ref{fig:nfwsis}, Table~\ref{tab:nfwsis}). So, for nearly isolated galaxies, our observation prefers dark matter halos over MOND.

\begin{table}[!t]
 \centering
 \caption{Primary-interval slope $b$ and NFW--SIS model comparisons. Slopes are in $10^4\,\vfit$. The table gives the NFW halo mass in $\mathrm{M_\odot}$ fitted at $R<0.3\,\mathrm{Mpc}$. For the fit to all 13 bins at $R<1\,\mathrm{Mpc}$, it gives $\Delta\chi^2=\chi^2_{\rm SIS}-\chi^2_{\rm NFW}$ and its Gaussian significance $\sigma_{\rm cmp}$ for one additional parameter. A positive $\Delta\chi^2$ favors NFW. The last two columns give the significance at which the prediction of the $R<0.3\,\mathrm{Mpc}$ fit is rejected for $0.3<R/\mathrm{Mpc}<1$.}
 \label{tab:nfwsis}
 \footnotesize
 \setlength{\tabcolsep}{2.5pt}
 \begin{tabular}{lccrccc}
  \toprule
  & & & \multicolumn{2}{c}{Full fit} & \multicolumn{2}{c}{Outer} \\
  & & & \multicolumn{2}{c}{$R<1\,\mathrm{Mpc}$} & \multicolumn{2}{c}{prediction} \\
  Sample & $b$ & $\log_{10}(M_{200\rm c}/\mathrm{M_\odot})$ & $\Delta\chi^2$ & $\sigma_{\rm cmp}$ & NFW & SIS \\
  \midrule
  LOW & $-1.43\pm0.55$ & 12.062 & 37.3 & $6.1\sigma$ & $1.5\sigma$ & $4.5\sigma$ \\
  MID & $-0.60\pm0.39$ & 12.200 & 48.7 & $7.0\sigma$ & $2.5\sigma$ & $7.1\sigma$ \\
  HIGH & $+0.68\pm0.44$ & 12.238 & $-17.3$ & $-4.2\sigma$ & $4.8\sigma$ & $1.3\sigma$ \\
  LOW--HIGH & $-2.04\pm0.64$ & & & & & \\
  1-Mpc veto & $-1.07\pm0.48$ & 12.498 & 29.1 & $5.4\sigma$ & $0.7\sigma$ & $3.2\sigma$ \\
  \bottomrule
 \end{tabular}
\end{table}

\subsection{Flat rotation curves arise from the environment}
\label{sec:envflat}

Around the high-density lenses, the circular velocity profiles have a different shape: they do not decline. The HIGH sample has a positive slope that stays positive under every variation in Figure~\ref{fig:bforest} (Table~\ref{tab:nfwsis}). The rotation curves now prefer SIS over NFW. SIS is preferred over NFW by $4.2\sigma$, where the NFW constrained at $R<0.3\,\mathrm{Mpc}$ is rejected at $4.8\sigma$ at large radii. These results are similar to the measurement of \citet{Mistele2024}.

The difference in slope comes from the environment. 
At matched stellar mass, redshift, color, and morphology, the paired LOW--HIGH slope difference is significant at $3.2\sigma$ (Table~\ref{tab:nfwsis}). 

The flattening arises beyond the scale radius of dark matter halos. In high-density environments, there are two mechanisms to boost the circular velocity. One is the two-halo term from matter correlated with the lens, whose amplitude grows with environment at fixed stellar mass. The other is satellites misidentified as centrals in the group catalog, whose host halos enter the stack at larger radii more often in dense environments \citep{Skibba2011}. 

\subsection{Spectroscopic completeness}
\label{sec:robustness}

A common concern for spectroscopic selection is incompleteness. 
The spectroscopic selection misses potential neighbors due to the incompleteness in target selection, fiber assignment and redshift measurement. Those missing neighbors affect the isolation and environment labels. However, a missed neighbor can only lower the environmental score of a lens, so LOW can gain crowded lenses, whereas HIGH cannot gain isolated ones. Because the rotation curve flattens with environment, this misclassification flattens the LOW profile rather than sharpening it. We test this by adding BGS Faint galaxies with reliable spectroscopic redshifts to the neighbor catalog, keeping everything else fixed. The changes are asymmetric, as expected from the one-sided errors: some LOW lenses move to a denser class, whereas no HIGH lens moves to LOW. After re-ranking and re-matching, the LOW decline steepens slightly (Appendix~\ref{app:subsets}).

\section{Failure of photometric isolation}
\label{sec:photoz}

In Section~\ref{sec:results}, we get declining rotation curves around isolated galaxies, in contrast to Mistele et al. \cite{Mistele2024,Mistele2024a}. Here we investigate the origin of this discrepancy. 

\subsection{Unreliable isolation labels from redshift-error contamination}
\label{sec:labels}

It is rarely a good idea to define a spherical veto of several Mpc in photometric redshift (photo-$z$) space. In the \citet{Mistele2024} selection, the ANNz2 photo-$z$ for coordinate transformation has a scaled median absolute deviation of $0.018(1+z)$ \citep{Bilicki2021}. Converted to the line-of-sight position, this is an uncertainty of about $70\,\mathrm{Mpc}$, one order of magnitude larger than the isolation veto radius.

To quantify how this redshift uncertainty contaminates the isolated lens sample and affects the reconstructed rotation curve, we inject KiDS-scale redshift errors into DESI and repeat the selection and measurement with and without the redshift errors. We use the Bright Galaxy Survey (BGS) of DESI Data Release 1 (DR1) \citep{DESI2025DR1}, whose redshift errors are negligible on the scale of the aperture. Its flux limits, $r<19.5$ for BGS Bright and $r<20.175$ for BGS Faint \citep{Hahn2023}, set which neighbors can be counted (Section~\ref{sec:robustness}). The parent catalog of this test contains all reliable BGS Bright and Faint spectra with FastSpecFit stellar masses. We assign each galaxy
\begin{equation}
 z_{\rm noisy}=z_{\rm spec}+\epsilon,
 \qquad \epsilon\sim\mathcal{N}\!\left(0,[0.018(1+z_{\rm spec})]^2\right),
 \label{eq:desinoise}
\end{equation}
where $z_{\rm spec}$ is the DESI spectroscopic redshift. We then apply the \citet{Mistele2024a} isolation selection on both the branch with DESI redshift and with the degraded redshift precision.

We compare the noisy branch with the true branch to quantify the contamination (Appendix~\ref{app:injection}). Before the footprint cuts, the noisy branch selects more than twice as many lenses as the spectroscopic branch, and 75.5\% of the noisy-branch lenses fail the spectroscopic isolation criterion and enter as contaminants. Almost all contaminants have a sufficiently massive spectroscopic neighbor within the 4-Mpc selection radius. For 42\% of them, the nearest neighbor with $>10\% M_*$ lies at a projected separation of less than 1\,Mpc. Over $1<R_{\rm p}/\mathrm{Mpc}<4$, the noisy branch has three times the spectroscopic neighbor density of the spectroscopic branch. Most lenses in the noisy branch therefore have a physical neighbor inside the selection aperture, contributing to the outskirt circular velocity profile.

\subsection{Redshift errors raise the outer rotation curve}
\label{sec:desinoise}

We measure the lensing signal of both DESI branches and then reconstruct the rotation curves as we did for other samples. The injected redshift errors barely change the redshift distribution of the lens population, so their difference comes from the selection rather than lensing efficiency.

We find clear evidence of redshift-error impacts, as shown in the bottom-right panel of Figure~\ref{fig:nfwsis}. At small radii, the two rotation curves agree well. Beyond the inner region, the rotation curve of the branch with degraded redshift precision lies above the spectroscopic one. Over $0.1<R/\mathrm{Mpc}<1$, the photo-$z$ errors yield a positive paired slope difference at the $3.2\sigma$ level. \citet{Brouwer2021} predicted this effect with mock catalogs, in which photometric redshift errors raised the signal of the isolated sample at $R>0.3\,\mathrm{Mpc}$. Both rotation curves are lower than the \cite{Mistele2024a} sample, which is expected because the selected DESI sample has a lower mean stellar mass. 

The different outskirts of the two curves decisively attribute the discrepancy between \cite{Mistele2024a,Mistele2024} and our spectroscopic results to the redshift errors. We then conclude that the MOND-like flat rotation curves reported by \citet{Mistele2024} are an artifact of photometric isolation rather than evidence against dark matter halos.

\section{Conclusions}
\label{sec:conclusions}

We measure megaparsec-scale weak-lensing rotation curves of galaxies in spectroscopically defined environments. We find that isolated galaxies have declining rotation curves consistent with NFW halos, whereas galaxies in dense environments show flat or rising curves from surrounding structures. We show that photometric redshift errors misclassify non-isolated galaxies as isolated and dramatically flatten the measured rotation curve. We conclude that the flat megaparsec-scale rotation curves reported by \citet{Mistele2024} are an artifact of photometric isolation rather than evidence against dark matter halos. Weak-lensing tests of outer halo profiles therefore require spectroscopic redshifts.

\acknowledgments
QL and KD were supported in part by the U.S. Department of Energy, Office of Science, Office of High Energy Physics, under award No. DESC0009959.

We thank the KiDS, DESI, DES, and DECADE teams for their work in producing and releasing the calibrated data products that made this work possible.

\paragraph{Author contributions.} QL conceived the project, performed the analysis, and wrote the manuscript. KD, MK, SL, WL, and ZZ discussed the results and commented on the manuscript.

\paragraph{Use of AI tools.} We used the AI assistant Codex (GPT 5.6 sol) and Claude Code (Claude Opus 5.5) to help write the computing and plotting scripts. The core modules of the analysis, however, are the publicly available \texttt{dsigma} package \citep{Lange2022}. All analysis presented in this paper are designed by QL. We also used Gemini 3.1 pro and 4 Neon to edit the language of the manuscript. Appendix.~C was drafted by GPT 5.6 sol based on the analysis codes and result files, and then rewritten by QL. The authors checked all code, results, and text, and take full responsibility for the content of this paper.

\paragraph{Facilities and software.} Mayall (DESI), Blanco (DECam), VST (OmegaCAM); dsigma \citep{Lange2022}.

\paragraph{Data availability.} All survey catalogs used in this work are public. The derived profiles and covariance matrices are available on Zenodo (\href{https://doi.org/10.5281/zenodo.25262072}{doi:10.5281/zenodo.25262072}). The analysis code is hosted in the \href{https://github.com/qxli2333/lensing-rotation-curves}{lensing-rotation-curves repository}.

\appendix

\section{Data sets and lens selection}
\label{app:data}
\label{app:selection}

\subsection{KiDS and the photometrically isolated sample}
\label{app:photoz}
\label{app:control}

KiDS is a European Southern Observatory (ESO) wide-field optical imaging survey designed for weak-lensing cosmology, using the 2.6-m Very Large Telescope (VLT) Survey Telescope and its one-degree OmegaCAM \citep{deJong2013}. Complemented by VISTA Kilo-degree Infrared Galaxy (VIKING) survey, the KiDS Data Release 4 (KiDS DR4) covers 1,006 square-degree with $ugriZYJHK_{\rm s}$ images \citep{Kuijken2019}.  We use the KiDS-Bright sample defined by $r_{\rm AUTO}<20$. Its stellar masses come from LePhare fits to the nine-band fluxes, and its colors from Gaussian-aperture-and-PSF (GAaP) photometry \citep{Bilicki2021}.

The KiDS-1000 weak-lensing shear catalog \citep{Giblin2021} contains \textit{lens}fit shape measurements of 21 million galaxies from the $r$-band images. The sources fall into five tomographic bins of photometric redshift, whose redshift distributions are calibrated with self-organizing maps \citep{Hildebrandt2021}.

In the construction of \citet{Mistele2024a}, each object has its angular-diameter distance $D_{\rm A}$ as the radial Cartesian coordinate, which is not a line-of-sight metric distance. For a close pair at mean redshift $z$, $\Delta D_{\rm A}\simeq f(z)\,\Delta r$ with $f=1-D_{\rm C}(z)H(z)/[c(1+z)]$, where $D_{\rm C}$ is the comoving distance and $\Delta r$ the proper separation. Here $f<1$, and $f$ decreases with redshift. Transverse separations $D_{\rm A}\theta$ are unaffected, so the nominal $4\,\mathrm{Mpc}$ sphere is a spheroid elongated along the line of sight, more so at higher redshift. The selection volume is therefore larger than stated and changes shape across the sample. We reproduce this convention so that our labels can be compared with those of \citet{Mistele2024a}.

For the matched control sample, we draw the control galaxies separately for the early- and late-type classes divided at $u-r=2.5$. The two catalogs are disjoint, and the control pool is not filtered on neighbors, group membership, or local density. Both the \cite{Mistele2024a} sample and the control sample pass the cross component systematic test.

\subsection{DESI and the DECam source catalogs}

DESI is a fiber-fed multi-object spectrograph installed at prime focus on the Mayall 4-m telescope at Kitt Peak National Observatory \citep{DESI2016PartII,DESI2022Instrument}. Its 3.2-degree corrector feeds 5,020 robotic fiber positioners, and ten spectrographs record spectra from nearly 5,000 targets per exposure \citep{Miller2024Corrector,Poppett2024Fiber,DESI2022Instrument}. The five-year baseline survey was designed to cover 14,000 deg$^2$ and obtain spectra for about 40 million galaxies and quasars, enabling measurements of baryon acoustic oscillations and redshift-space distortions \citep{DESI2016PartI,DESI2022Instrument,Schlafly2023SurveyOps, Adame2025DESI2024VII,DESI2025DR2ResultsII}. Within this survey, the Bright Galaxy Survey (BGS) observes nearby galaxies in bright time, whose BRIGHT sample is magnitude-limited at $r<19.5$. The FAINT sample spans $19.5<r<20.175$ with additional fiber-magnitude and color cuts \citep{Hahn2023}. DESI DR1 contains the first 13 months of main-survey observations and the uniformly reprocessed validation sample \citep{DESI2025DR1}. Based on the calibrated spectra and redshift measurements \citep{Schlafly2023SurveyOps,Guy2023SpectroPipeline}, the iron DR1 large-scale-structure catalogs are constructed by applying quality cuts and assigning weights to correct for fiber collisions, redshift failures, and imaging systematics \citep{DESILSScatalog}.

The Dark Energy Camera (DECam) is a 570-megapixel camera with a 2.2-degree field of view, installed on the Blanco 4-m telescope at Cerro Tololo Inter-American Observatory \citep{Flaugher2015}. The Dark Energy Survey (DES) used DECam to image about 5,000 deg$^2$ of the southern sky in the $grizY$ bands \citep{DESOverview2016}. We use the DES Y3 weak lensing sample \citep{Gatti2021, Myles2021}.
The DECADE weak-lensing data set is assembled from public $griz$ DECam images, including survey and community programs, mostly from the DECam Legacy Survey (DECaLS), the DECam Local Volume Exploration survey (DELVE), and the DECam eROSITA Survey \citep{Anbajagane2025}. 
All three sample are processed uniformly with the DES Data Management pipeline. The galaxy shapes are measured and calibrated with metacalibration and validated with image simulations \citep{Anbajagane2025}. DECADE covers $5412\,\mathrm{deg}^{2}$ in the northern Galactic cap and $3356\,\mathrm{deg}^{2}$ in the southern Galactic cap outside the DES footprint \citep{Anbajagane2026DECADEV,Gatti2021}. The shape catalog and shear calibration are presented by \citet{Anbajagane2025}, with source redshift calibration in \citep{Anbajagane2025PhotoZ, Anbajagane2026DECADEV, Myles2021}. 

\subsection{Selection cuts}
\label{app:cuts}

We use stellar masses from FastSpecFit and single-component S\'ersic indices from the Legacy Surveys Data Release 9 (DR9) \citep{Dey2019}. The geometric coverage fraction $f_{\rm geom}$ is defined as the fraction of the area within $4\,\mathrm{Mpc}$ of the lens that is covered by the lensing source catalogs and DESI DR1 observing pointings. The spectroscopic completeness $C_{\rm spec}$ is the fraction of reachable BGS targets in that area that pass the spectroscopic quality cuts. We use the \texttt{Z\_not4clus} column in the large-scale-structure catalogs as the redshifts. We require \texttt{ZWARN}$=0$, \texttt{DELTACHI2}$>40$, \texttt{COADD\_FIBERSTATUS}$=0$, and $0.1<z<0.4$, which is stricter than the requirement for BAO and RSD measurements. Table~\ref{tab:samples} lists the number of lenses with at least one valid source pair in each source footprint.

\begin{table}[!htb]
\centering
\caption{Environment lens selection from the DESI DR1 BGS Bright parent catalog. The candidate-central conditions are applied together, so the intermediate counts depend on their order but the final count does not. Redshifts are the large-scale-structure \texttt{Z\_not4clus} values, central ranks come from Gfinder, and stellar masses from FastSpecFit. A HEALPix pixel counts as covered when it holds at least 100 DECADE or DES~Y3 sources and at least one reachable BGS target. The veto samples are selected separately (Table~\ref{tab:samples}).}
\label{tab:cascade}
\begin{tabular}{lr}
\toprule
Criterion & Remaining \\
\midrule
BGS Bright parent & 6,662,196 \\
\texttt{ZWARN}$=0$ & 4,216,353 \\
\texttt{DELTACHI2}$>40$ & 4,185,769 \\
\texttt{COADD\_FIBERSTATUS}$=0$ & 4,185,640 \\
$z>0.1$ & 3,535,170 \\
$z<0.4$ & 3,315,276 \\
Gfinder central & 2,810,865 \\
Covered pixel & 1,331,388 \\
\midrule
$f_{\rm geom}>0.95$ & 1,236,978 \\
$C_{\rm spec}>0.80$ & 367,455 \\
\bottomrule
\end{tabular}
\end{table}

\begin{table}[!htb]
\centering
\caption{DESI lens samples in the lensing measurement: the number of lenses with at least one valid source pair, in total and in each source footprint. The veto-sample numbers are effective lens counts after their own selection, including the lens magnitude limit, and after source pairing. They are not successive cuts on the environment sample.}
\label{tab:samples}
\begin{tabular}{llrrrr}
\toprule
Sample & Redshift & Total & DECADE NGC & DECADE SGC & DES Y3 \\
\midrule
LOW & $0.1<z<0.4$ & 84,850 & 72,730 & 7,467 & 4,653 \\
MID & $0.1<z<0.4$ & 145,397 & 124,700 & 12,450 & 8,247 \\
HIGH & $0.1<z<0.4$ & 137,208 & 117,484 & 11,472 & 8,252 \\
1-Mpc veto & $0.05\leq z\leq0.50$ & 66,218 & 55,209 & 6,170 & 4,839 \\
2-Mpc veto & $0.05\leq z\leq0.50$ & 33,177 & 27,555 & 3,201 & 2,421 \\
\bottomrule
\end{tabular}
\end{table}

\subsection{Environment ranking}
\label{app:envrank}

We rank all candidate centrals, before the cuts in $f_{\rm geom}$ and $C_{\rm spec}$. The environment sample is therefore not split 30:40:30: among candidate centrals with $C_{\rm spec}<0.6$, LOW is over-represented and HIGH under-represented.

In the definition of the $S$ score, the kernel scale of $2\,\mathrm{Mpc}$ is comparable to the apertures of one to two $\mathrm{Mpc}/h$ in spectroscopic environment studies \citep{Cooper2005,Haas2012}. The conventional window $|\Delta v|<1000\,\mathrm{km\,s^{-1}}$ spans cluster velocity dispersions while retaining sensitivity at low density \citep{Cooper2005}. We rank within cells of stellar mass and redshift to separate an environmental trend from the correlation between stellar mass and density \citep{Cooper2010,Peng2010}.

\subsection{Veto samples}
\label{app:veto}

Lenses of the veto samples (Section~\ref{sec:env}) must also have $f_{\rm img}\geq0.95$, measured from Legacy Surveys DR9 random positions, and $f_{\rm bound}\geq0.85$. Spectra from external surveys enter the veto, and close pairs from shredded images are ignored.

\subsection{Redshift-error injection into DESI}
\label{app:injection}

We apply the coordinate construction of \citet{Mistele2024a}, $\boldsymbol{x}=D_{\rm A}(z)\hat{\boldsymbol{n}}$, where $\hat{\boldsymbol{n}}$ is the sky direction. In each branch, lenses must have $0.1<z<0.5$ and $\log_{10}(M_\star/\mathrm{M_\odot})<11.1$, whereas neighbors need not. Stellar masses are not perturbed. Before the footprint cuts, the noisy branch contains more than twice as many lenses as the spectroscopic branch. Only a minority of the lenses selected with noisy redshifts therefore pass the same criterion with spectroscopic redshifts. 
\section{Lensing measurement and halo models}
\label{app:lensing}

Here we summarize the additional technical details of the lensing estimator, covariance matrix, and halo-model projections introduced in Section~\ref{sec:methods}. For a source redshift distribution $p_{\rm s}(z_{\rm s})$, the lensing efficiency is
\begin{equation}
 \left\langle\Sigma_{\rm crit}^{-1}\right\rangle(z_{\rm l})
 =\int_{z_{\rm l}}^\infty p_{\rm s}(z_{\rm s})
  \Sigma_{\rm crit}^{-1}(z_{\rm l},z_{\rm s})\,\mathrm{d}z_{\rm s}.
 \label{eq:lensingefficiency}
\end{equation}
We combine this efficiency with the source weight and shear response of each lens--source pair.

The response matrix $\mathcal{R}$ is applied for each tomographic bin through $\langle e_{\rm t}\rangle=\mathcal{R}_{\rm t}\gamma_{\rm t}$. A $\Delta z > 0.2$ cut is applied in rejecting tomographic bins. The random sample for lensing null test is the official BGS Bright random catalog with redshift matched to each lens sample.

The jackknife regions are much larger than the angle subtended by $5\,\mathrm{Mpc}$ at the lens redshifts. On these scales, random-subtracted jackknife covariances agree with the galaxy--galaxy lensing covariance in simulation tests \citep{Shirasaki2017}.

A sample covariance has a biased inverse. To correct this, we multiply the precision matrix of the null tests and slope fits by $\alpha_p=(N_{\rm JK}-p-2)/(N_{\rm JK}-1)$, where $p$ is the number of bins and $N_{\rm JK}=64$ \citep{Hartlap2007}. The rescaled precision matrix is unbiased on average, but its scatter still broadens the tails of a $\chi^2$ statistic \citep{SellentinHeavens2016}. We therefore also compute Hotelling-calibrated tail probabilities from the uncorrected quadratic form \citep{Hotelling1931TheGO}.

For the paired LOW--HIGH difference, we apply equation~\eqref{eq:deprojection} to the paired differences within each jackknife realization. As sensitivity tests of the deprojection, we replace the $R^{-1}$ continuation with zero or with $R^{-2}$, and we set the measured $\Delta\Sigma$ to zero above 2 or $3\,\mathrm{Mpc}$ (Appendix~\ref{app:radial}).

\subsection{NFW and SIS models}
\label{app:models}

For the NFW profile defined in Section~\ref{sec:methods}, the projected density is written in terms of $X=R/r_{\rm s}$ and
\begin{equation}
 \mathcal{Q}(X)=
 \begin{cases}
  \displaystyle \frac{2}{\sqrt{1-X^2}}
   \operatorname{arctanh}\sqrt{\frac{1-X}{1+X}}, & X<1,\\
  1, & X=1,\\
  \displaystyle \frac{2}{\sqrt{X^2-1}}
   \arctan\sqrt{\frac{X-1}{1+X}}, & X>1.
 \end{cases}
 \label{eq:nfwq}
\end{equation}
Define $\mathcal{F}(X)=[1-\mathcal{Q}(X)]/(X^2-1)$ for $X\ne1$, with $\mathcal{F}(1)=1/3$, and $\mathcal{G}(X)=\ln(X/2)+\mathcal{Q}(X)$. The surface density and excess surface density are
\begin{equation}
 \Sigma_{\rm NFW}(R)=2\rho_{\rm s}r_{\rm s}\mathcal{F}(X),
 \qquad
 \Delta\Sigma_{\rm NFW}(R)=2\rho_{\rm s}r_{\rm s}\left[\frac{2\mathcal{G}(X)}{X^2}-\mathcal{F}(X)\right].
 \label{eq:nfwdeltasigma}
\end{equation}
We evaluate the NFW quantities at the effective redshift of each sample. We report the $\chi^2$ probability of the outer prediction and that of the inner fit. In the full fit at $R<1\,\mathrm{Mpc}$, we restrict the NFW parameters to $9<\log_{10}(M_{200\rm c}/\mathrm{M_\odot})<15$ and $1<c_{200\rm c}<30$ and leave the SIS amplitude free.

\section{Robustness tests}
\label{app:nulls}

We carry out a series of robustness tests to make sure our results are not driven by systematics, as summarized in Figure~\ref{fig:bforest}.

\subsection{Lensing systematics}
\label{app:lenssys}

\begin{figure}[!htb]
 \centering
 \includegraphics[width=0.9\textwidth]{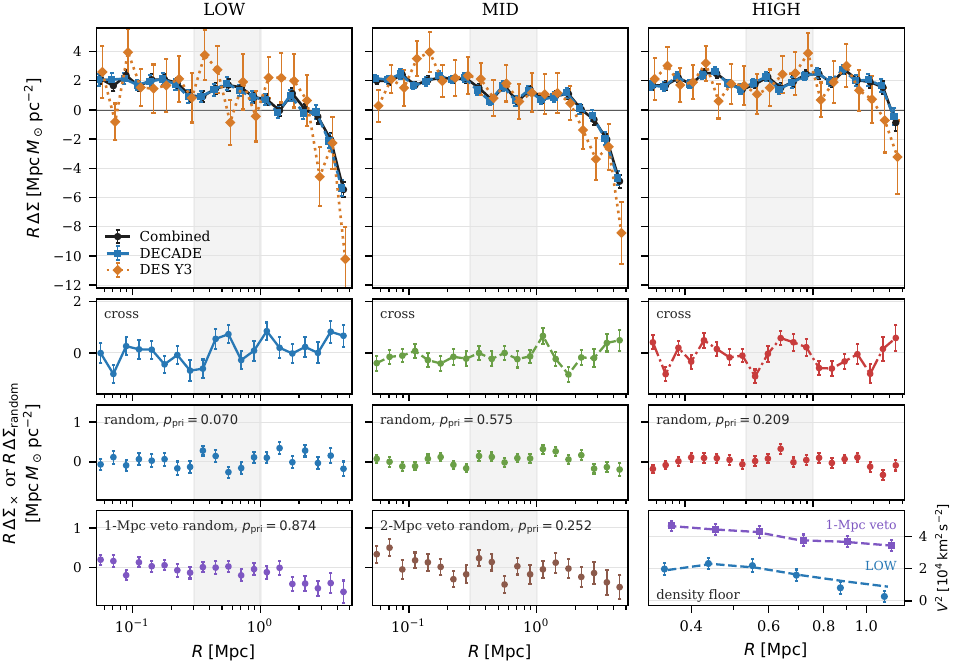}
 \caption{Source consistency, shear null tests, and matter-density floor. Top row: random-subtracted tangential signals of LOW, MID, and HIGH from DECADE and DES Y3 and their inverse-covariance combination. Second row: combined cross component. Third and fourth rows: tangential signal around the matched random catalogs for the environment samples and for the 1- and 2-Mpc veto samples, combined over DECADE NGC, DECADE SGC, and DES Y3. The listed probabilities refer to a test of the primary-interval measurements against zero, with the finite-jackknife correction. Bottom right: matter-density floor (Appendix~\ref{app:radial}). Points are the LOW and 1-Mpc veto $V^2$, and dashed curves are the nearest profiles, in the covariance metric, that satisfy the floor between adjacent bins. The veto-sample $V^2$ already satisfies the floor, so its dashed curve passes through the points. The shaded region is the primary interval. The cross-component null tests are listed in Table~\ref{tab:lensingchecks}.}
 \label{fig:lensingchecks}
\end{figure}

The cross-component lensing signal and the tangential signal around random points are expected to be zero unless systematics are present. We use them as null tests of the lensing measurement, especially for additive bias. 
Figure~\ref{fig:lensingchecks} shows the tangential signals and shear tests, and Table~\ref{tab:lensingchecks} lists the mean projected signal and the cross-component tests of each sample.

\begin{table}[!htb]
\centering
\caption{Shear systematics of the fiducial samples. $\langle\Delta\Sigma\rangle$ is the covariance-weighted mean over the primary interval $0.3<R/\mathrm{Mpc}<1$, in $\mathrm{M_\odot\,pc^{-2}}$, for the combined measurement and for DECADE and DES Y3 separately. $p_\times$ is the $\chi^2$ probability of the cross component against zero at $R<1\,\mathrm{Mpc}$ and over the primary interval, with the finite-sample-corrected precision matrix. $b$ is the primary-interval slope of the tangential profile and $b_\times$ that of the cross component passed through the same deprojection, both in $10^4\,\vfit$. The paired LOW--HIGH quantities are formed within shared jackknife realizations.}
\label{tab:lensingchecks}
\resizebox{\textwidth}{!}{\begin{tabular}{lccccccc}
\toprule
& \multicolumn{3}{c}{$\langle\Delta\Sigma\rangle$} & \multicolumn{2}{c}{$p_\times$} & \multicolumn{2}{c}{Slope} \\
\cmidrule(lr){2-4}\cmidrule(lr){5-6}\cmidrule(lr){7-8}
Sample & Combined & DECADE & DES Y3 & $R<1$ & Primary & $b$ & $b_\times$ \\
\midrule
LOW & $1.98\pm0.27$ & $1.89\pm0.29$ & $1.83\pm1.24$ & 0.079 & 0.046 & $-1.43\pm0.55$ & $0.56\pm0.56$ \\
MID & $1.73\pm0.20$ & $1.67\pm0.21$ & $2.01\pm0.92$ & 0.919 & 0.920 & $-0.60\pm0.39$ & $0.21\pm0.40$ \\
HIGH & $3.21\pm0.21$ & $3.11\pm0.22$ & $3.92\pm0.89$ & 0.027 & 0.0038 & $0.68\pm0.44$ & $0.43\pm0.41$ \\
LOW--HIGH & --- & --- & --- & 0.553 & 0.474 & $-2.04\pm0.64$ & $0.27\pm0.67$ \\
1-Mpc veto & --- & --- & --- & 0.539 & 0.276 & $-1.07\pm0.48$ & $-0.38\pm0.38$ \\
2-Mpc veto & --- & --- & --- & 0.037 & 0.250 & $-1.31\pm0.72$ & $-0.79\pm0.73$ \\
\bottomrule
\end{tabular}}
\end{table}

To bound how much of a measured slope a residual shear could produce, we pass the measured cross component through the deprojection and the slope fit as if it were a $\Delta\Sigma$ signal. For LOW, the resulting cross slope is consistent with zero (Table~\ref{tab:lensingchecks}). The LOW cross component fails its null test marginally over the primary interval but passes with the Hotelling-calibrated tail probability. All other single-sample cross slopes are also consistent with zero. 

The DECADE and DES Y3 $\Delta\Sigma$ profiles agree for all five selections, and the LOW and veto-sample declines persist with DECADE alone (Figure~\ref{fig:bforest}). All five selections pass both tests of the tangential signal around random points (Figure~\ref{fig:lensingchecks}).

\subsection{Large-scale assumptions of the deprojection}
\label{app:radial}

The deprojection is non-local: $V^2(R)$ depends on $\Delta\Sigma(R')$ at every $R'\geq R$, so a slope over the primary interval also depends on the outer bins. In the last two bins, the LOW and MID signals are significantly negative. Because $\Delta\Sigma$ measures the mass excess, a non-negative matter density sets a lower bound. The LOW and MID profiles cross this floor in their outermost bins (Figure~\ref{fig:lensingchecks}, bottom right).

We test the impact of these anomalous outer bins by setting the measured signal to zero above 2 or $3\,\mathrm{Mpc}$. The LOW decline weakens to about $2.1\sigma$, and the veto-sample slopes steepen (Figure~\ref{fig:bforest}). Following \citet{Mistele2024a}, we continue $\Delta\Sigma\propto R^{-1}$ beyond the last measured bin, which corresponds to a flat rotation curve. We also test the impact of this assumption by setting it to zero or replacing it with $R^{-2}$. We find that both barely change the shape of reconstructed rotation curves. 

\subsection{Lens sample completeness}
\label{app:subsets}

Figure~\ref{fig:bforest} shows the completeness tests of the environment and veto samples.

For the environment samples, we extend the neighbor catalog by adding BGS Faint and repeat the ranking and matching. The LOW slope steepens slightly to $(-1.57\pm0.54)\vfour$. We also re-match the samples within two subsets whose qualifying companions are less affected by the flux limit: the lenses at $z\leq0.20$ and those whose half-mass companions are expected above the flux limit (``mass envolop''). Measured with DECADE only, the LOW slope stays negative in both subsets, with larger errors. The LOW slope barely changes when we match the samples separately in each source footprint.

A single missed companion lets a lens that should be vetoed appear isolated. Veto samples therefore depend on the spectroscopic coverage of the companions rather than of the lenses. This coverage stays high up to $m_z=18.5$ and falls steeply beyond.

We estimate the contamination in cells of lens properties and tile coverage, where we model the observed companion count as the true count thinned by the aperture coverage. Because clustering makes the counts overdispersed, we fit a negative binomial and obtain a contamination of 5.6\% for the 1-Mpc sample. We model the veto stack as a two-component mixture with the contamination $c$, $\Delta\Sigma_{\rm veto}=(1-c)\Delta\Sigma_{\rm isolated}+c\Delta\Sigma_{\rm comp}$. The comparison stack $\Delta\Sigma_{\rm comp}$ contains lenses with either exactly one or at least one companion. The corrected slope is slightly steeper than the measured one. For both apertures, the slopes remain negative after the correction and under the restriction to \texttt{NTILE}$\geq4$ (Figure~\ref{fig:bforest}). 

Without the depth limit, the 1-Mpc slope is steeper (Figure~\ref{fig:bforest}), although the sample is less pure. Missed companions thus make the veto-sample rotation curves flatter, so they cannot produce the measured declines.

\bibliographystyle{unsrtnat}
\bibliography{references}

\end{document}